\documentclass[aps,prb,twocolumn,longbibliography,groupedaddress,showpacs,floatfix,superscriptaddress]{revtex4-2}
\usepackage{graphicx}  
\usepackage{dcolumn}   
\usepackage[english]{babel}
\usepackage{bm}       
\usepackage{amsmath, amsthm, amssymb}
\usepackage{bbold}
\usepackage{amsmath}
\usepackage{booktabs}
\usepackage{mathrsfs}
\usepackage{array}
\usepackage{multirow}
\usepackage{physics}
\usepackage[dvipsnames,usenames]{color}
\usepackage{soul} 
\usepackage{ulem} 
\usepackage{orcidlink}

\usepackage{hyperref}
\hypersetup{
    citecolor=blue,
    colorlinks=true,
    linkcolor=blue,
    filecolor=blue,      
    urlcolor=blue,
    pdftitle={Topological percolation},
    pdfpagemode=FullScreen,
    }

\emergencystretch=\maxdimen
\begin{document}

\normalem

\title{Geometric and topological quantum criticality in the diluted Haldane model}

\author{W. S. Oliveira \orcidlink{0000-0001-8892-845X}}
\affiliation{Centro Brasileiro de Pesquisas Físicas, Rua Doutor Xavier Sigaud 150, 22290-180 Rio de Janeiro -- RJ, Brazil}

\author{Marcus V. de S. Ferraz 
\orcidlink{0009-0003-0079-2247}}
\affiliation{Instituto de F\'\i sica, Universidade Federal do Rio de Janeiro
 21941-972 Rio de Janeiro -- RJ, Brazil}

\author{Caio Lewenkopf \orcidlink{0000-0002-2053-2798}} 
\affiliation{Instituto de F\'\i sica, Universidade Federal do Rio de Janeiro
21941-972 Rio de Janeiro -- RJ, Brazil}
\affiliation{Institut f\"ur Theoretische Physik, Universit\"at Regensburg, D-93040 Regensburg, Germany}

\author{Sebasti\~ao dos A. Sousa-Júnior\,\orcidlink{0000-0002-4266-3780}}
\affiliation{Instituto de F\'\i sica, Universidade Federal do Rio de Janeiro
21941-972 Rio de Janeiro -- RJ, Brazil}

\begin{abstract}
We investigate the interplay between geometric percolation, electronic localization, and topology in the site-diluted Haldane model, addressing whether the percolation picture of the integer quantum Hall transition extends to Chern insulators with atomic-scale geometric disorder.
Combining localization diagnostics with global and local real-space topological markers, we map the phase diagram as a function of site occupation probability $p$ and Semenoff mass $\Delta$.
The quantum percolation threshold $p_q$ at $E=0$ coincides within numerical accuracy with the global topological transition boundary. 
Finite-size scaling of the level-spacing ratio yields a localization-length exponent $\nu^{p_q} =2.52(8)$, consistent with integer quantum Hall criticality.
Real-space analysis reveals interpenetrating trivial and topological domains separated by interfaces where the spectral-localizer gap closes. 
Remarkably, sites characterized by a nearly quantized local Chern marker form spanning clusters only at a larger occupation probability, $p_c^{\mathrm{top}} > p_q$. 
For $\Delta/t_1 = 0.4$ and next-to-nearest hopping $t_2/t_1=0.2$, we obtain $p_q=0.81(1)$ and $p_c^{\mathrm{top}}=0.897(8)$, 
with a geometric correlation-length exponent $\nu^{\mathrm{top}} =1.36(4)$, 
matching two-dimensional classical percolation ($\nu^{p_c} = 4/3$).
Our results distinguish the geometric connectivity of locally topological regions from the quantum criticality governing the global topological phase transition, revealing how classical percolation and quantum Hall criticality emerge at distinct occupation probabilities in a Chern insulator without Landau quantization.

\end{abstract}

\date{\today}

\maketitle


\section{Introduction}
\label{sec:introduction}

Much of our understanding of the integer quantum Hall (IQH) plateau transition rests on percolation.
In a strong magnetic field and in the presence of a smooth random potential, electronic states within a Landau level follow equipotential lines and become extended only when these lines percolate across the sample~\cite{Trugman83}.
In the Chalker-Coddington network model~\cite{Chalker88}, chiral channels along the equipotentials are coupled by quantum tunneling at saddle points of the potential.
This tunneling changes the localization-length exponent from the classical percolation value $\nu=4/3$ to $\nu\approx2.6$~\cite{Lee1993,Huckestein95,Kramer2005}.
The underlying real-space picture has been directly visualized by scanning tunneling spectroscopy~\cite{Hashimoto2008}.

While the qualitative picture is well established, 
the precise value of the critical exponent remains a subject of debate. 
Numerical simulations yield $\nu\approx2.58$--$2.61$~\cite{Slevin09,Obuse2012,Puschmann2019,Dresselhaus2022}, 
whereas experiments report $\nu\approx2.38$~\cite{Li2009}, and alternative descriptions based on marginal scaling have been proposed~\cite{Zirnbauer2019,Dresselhaus2021}. 
Notably, a Chalker--Coddington network with random geometry yields $\nu\approx2.37$~\cite{Gruzberg2017}, suggesting that the geometry of the underlying network may itself influence the critical behavior.
These considerations raise the question of whether the percolation picture extends beyond the conventional setting of Landau quantization and smooth disorder.

A quantized Hall response does not require Landau levels, as first demonstrated by the Haldane model~\cite{Haldane1988}, the prototype of the quantum anomalous Hall (QAH) effect.
In the absence of additional symmetries, Chern insulators belong to the unitary class A \cite{Altland1997}, for which no metallic phase exists in two dimensions. 
A nonzero Chern number is thus associated with the existence of extended states at isolated energies.
As disorder increases, these critical energies approach each other and eventually annihilate, driving the system into a topologically trivial insulating phase~\cite{Halperin82,Onoda07,Prodan10,Castro15}.
In QAH materials, this transition to an Anderson insulator has been experimentally observed~\cite{Chang2016} and described within a quantum percolation framework~\cite{Wang2014}.
However, recent results suggest that spatially uncorrelated atomic-scale disorder may lead to  critical behavior beyond this percolation picture~\cite{Moors2025}.
Whether the percolation picture remains applicable when disorder consists of atomic-scale changes in lattice connectivity, rather than from a smooth potential, thus remains an open question. 
This issue is particularly timely in view of the direct imaging of Chern domains~\cite{Grover2022,Ferguson2023}.

Vacancies provide a natural realization of such disorder.
Unlike conventional forms of substitutional or structural  disorder~\cite{Assuncao2025, Costa2019, Focassio2021, Regis2024}, they remove all bonds attached to a site, making the lattice connectivity itself random.
This is the defining feature of the quantum percolation model (QPM)~\cite{Stauffer1992,Kirkpatrick1972,Odagaki80,Shapir82,Lee1985,Ujfalusi14}.
The emergence of extended states requires a site occupation $p$ above a quantum percolation threshold $p_q$, which generally exceeds the classical threshold $p_c$.
Despite early claims of complete localization in two dimensions~\cite{Shapir82, Soukoulis91, Avishai92}, subsequent numerical studies have provided substantial evidence for a localization-delocalization transition at a finite $p_q$~\cite{Nazareno02, Islam08, Schubert08, Gong09, Dillon14, Oliveira2021, Oliveira2025, Oliveira2026BKT, Oliveira2026quantum}, in contrast with the conventional two-dimensional Anderson model~\cite{Abrahams79}.
In these studies, however, $p_q$ is defined solely by localization diagnostics without reference to the topological properties of the electronic states. 
This distinction is particularly relevant given that vacancies in topological materials can host in-gap ring states~\cite{Slager15} and that vacancy disorder can even induce nontrivial topology in otherwise trivial materials~\cite{CrastodeLima2021,Lopes2026}.

The interplay between percolation and topology has only recently received attention.
Studies to date have addressed percolation in one-dimensional topological systems~\cite{Mondal23}, in a particle-hole-symmetric bond-diluted Chern insulator that hosts a diffusive metal~\cite{Pachhal25}, and in random and fractal lattices, where apparently nonuniversal exponents have been reported~\cite{Ivaki2020,Sahlberg2020,Ivaki2022}.
By contrast, studies of amorphous Chern insulators display integer quantum Hall criticality~\cite{Bera2024}.
Of particular relevance to our work, Ding and Queiroz proposed that the percolation of vacancy-bound ring states is the mechanism that drives the destruction of Chern phase upon dilution~\cite{Ding26}.
What remains lacking is a quantitative understanding of the interplay between the geometric connectivity of topological domains and electronic localization, including their respective critical length scales and the relation between the quantum percolation threshold $p_q$ and the global topological phase transition.

The diluted Haldane model provides a minimal setting to address this problem.
Beyond its theoretical simplicity, the model is also amenable to experimental realization: site dilution can be implemented in ultracold atoms~\cite{Jotzu14} as well as in photonic and mechanical platforms~\cite{Wang2009,Zhou2020,Mitchell2018}.
The latter platforms are particularly well suited to probing local topology using the spectral localizer~\cite{Cerjan2024,PhysRevLett.131.213801,PhysRevLett.132.073803}.

Here we show that the diluted Haldane model exhibits key features of the percolation picture of the plateau transition in the absence of a magnetic field and in the presence of atomic-scale geometric disorder.
Combining the level-spacing ratio and the participation entropy with the Bott index, the local Chern marker, and the spectral localizer, we find that two a priori independent thresholds coincide within numerical accuracy at $p_q$, namely the onset of extended states at $E=0$ and the transition of $\langle B\rangle$ from 0 to 1, identifying $p_q$ with the global topological phase boundary. 
The Chern domains resolved by the local markers form a spanning cluster at a distinct and larger threshold, $p_c^{\mathrm{top}}>p_q$.
The exponent obtained from the level statistics, $\nu^{p_q}=2.52(8)$, is compatible with the IQH criticality, whereas the Chern domains, although defined by a quantum mechanical, spatially nonlocal marker, exhibit geometric criticality consistent with the exponent $\nu^{p_c}=4/3$ of classical two-dimensional percolation.
Both exponents of the Chalker-Coddington picture thus appear in a single microscopic model, but governed by distinct transitions. 
In this setting, the disorder itself generates the topological domain structure, rather than imposing a network of chiral channels through a smooth potential. The interplay between the two characteristic length scales may also shed light on the apparently nonuniversal exponents of Refs.~\cite{Ivaki2020,Sahlberg2020}.
In the absence of particle-hole symmetry, we find no intervening metallic phase, in contrast with Ref.~\cite{Pachhal25}, while our real-space analysis provides a complementary perspective on the vacancy-driven mechanism proposed in Ref.~\cite{Ding26}.
Finally, our approach can be readily extended to amorphous and quasicrystalline systems as well as to experimental images of topological domains.

This paper is organized as follows.
Section~\ref{sec:model} introduces the site-diluted Haldane model, the localization diagnostics tools, as well as global and local topological invariants.
Section~\ref{sec:results} presents the results of the spectral and eigenstate statistics and the evolution of the topological invariants with dilution. 
Finally Sec.~\ref{sec:conclusions} summarizes our findings and discusses perspectives.

\color{black}

\section{MODEL AND METHODS}
\label{sec:model}

\subsection{Model Hamiltonian}

\begin{figure}[t]
\centering
\includegraphics[width=0.70\linewidth]{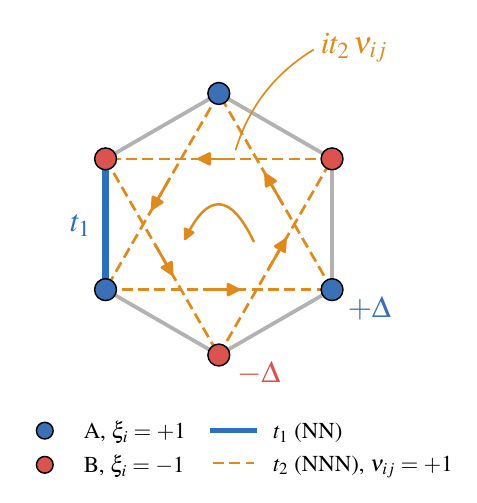}
\caption{Schematic of the Haldane model on the honeycomb lattice. 
Blue (red) circles denote sites of sublattice $A$ ($B$), with $\xi_i=+1$ ($-1$) and on-site energy $+\Delta$ ($-\Delta$). 
The solid blue line indicates the real NN hopping $t_1$, and the dashed orange arrows indicate the complex NNN hopping $it_2\nu_{ij}$ inside a hexagonal plaquette, drawn along the counterclockwise direction, for which $\nu_{ij}=+1$. In the diluted system, vacant sites are removed together with all NN and NNN bonds attached to them.}
\label{fig:haldane_lattice}
\end{figure}

We consider spinless fermions on a honeycomb lattice described by the Haldane model~\cite{Haldane1988},
\begin{equation}
H = -t_1 \sum_{\langle i,j\rangle} c_i^{\dagger} c_j
    + it_2 \sum_{\langle\langle i,j\rangle\rangle} \nu_{ij}\, c_i^{\dagger} c_j
    + \Delta \sum_i \xi_i\, c_i^{\dagger} c_i ,
\label{eq:H}
\end{equation}
where $c_i^{\dagger}$ ($c_i$) creates (annihilates) an electron at site $i$, and $\langle i,j\rangle$ and $\langle\langle i,j\rangle\rangle$ denote nearest-neighbor (NN) and next-nearest-neighbor (NNN) pairs, respectively.
Both sums run over ordered pairs, ensuring that each bond is counted in both directions.
The first term describes real NN hopping with amplitude $t_1$ (see Fig. \ref{fig:haldane_lattice}), which connects the two triangular sublattices $A$ and $B$, whereas the second term connects sites belonging to the same sublattice. 
Here, $\nu_{ij} = -\nu_{ji} = \pm 1$ depending on whether the electron hops from $j$ to $i$ turns counterclockwise ($+1$) or clockwise ($-1$) around the hexagonal plaquette. 
The antisymmetry of $\nu_{ij}$ guarantees that $H = H^{\dagger}$.
This NNN term corresponds to Haldane's staggered magnetic flux with phase $\phi = \pi/2$. 
The flux vanishes on average over each unit cell, but it threads opposite fluxes through the triangular subplaquettes. 
The last term represents a Semenoff mass, a staggered on-site potential with $\xi_i = +1$ ($-1$)
for $i \in A$ ($B$). In the clean limit, the spectrum consists of two energy bands separated at the Dirac points $K$ and $K'$ by gaps $2|\Delta \mp \Delta_c|$, where $\Delta_c \equiv 3\sqrt{3}\,|t_2|$.
The system is a Chern insulator with Chern number $\mathcal{C} = 1$ for $|\Delta| < \Delta_c$ and a trivial band insulator with $\mathcal{C}=0$ for $|\Delta| > \Delta_c$~\cite{Haldane1988}, the transition at $|\Delta| = \Delta_c$ occurring via the closing of the gap at a single Dirac point.

We consider a honeycomb lattice of $L\times L$ unit cells corresponding to $N = 2L^2$
sites. 
Each site is occupied independently with probability $p$ and vacant with probability $1-p$. 
Vacant sites are removed from the lattice together with all NN and NNN bonds attached to them. 
The Hamiltonian is then restricted to the single-particle subspace spanned by the remaining occupied sites. 
We therefore distinguish between $N=2L^2$, the total number of sites of the underlying (undiluted) lattice, and $N_{\mathrm{occ}}$, the number of occupied sites in a given realization, which fluctuates from sample to sample with mean $\langle N_{\mathrm{occ}}\rangle = pN$. 
Since each occupied site carries a single orbital, $N_{\mathrm{occ}}$ also sets the dimension of the single-particle Hilbert space. 
We retain the NNN hopping between two occupied sites even when the intermediate site is vacant, since $\nu_{ij}$ is fixed by the lattice geometry alone. 
As a consequence, the connectivity relevant for quantum transport is that of the diluted honeycomb lattice with both NN and NNN bonds. 
Its classical site percolation threshold, $p_c\approx0.36$ \cite{Xun2022}, lies well below that of the standard (NN-only) honeycomb lattice, $p_c\simeq0.6970$ \cite{Stauffer1992}. 
Throughout this section we take $t_1=1$ as the energy unit and fix $t_2=0.2$, so that in the clean limit the topological transition takes place at $\Delta_c=3\sqrt{3}\,t_2\approx1.04$.


%
%

\subsection{Level-spacing ratio}

The localization-delocalization transition is probed through spectral correlations. 
For each disorder realization, we obtain the $N_{\mathrm{occ}}$ real eigenvalues $E_n$ of $H$ by exact diagonalization and order them as $E_1 \le E_2 \le \dots \le E_{N_{\mathrm{occ}}}$. 
We define the consecutive level spacings $s_n = E_{n+1} - E_n$ and the ratio~\cite{Oganesyan2007,Atas2013}
\begin{equation}
r_n = \frac{\min(s_n, s_{n+1})}{\max(s_n, s_{n+1})}, \qquad 0 \le r_n \le 1.
\label{eq:r}
\end{equation}
The ratio $r_n$ is independent of the local density of states, so no spectral unfolding is required \cite{Atas2013}. 
We average $r_n$ over the eigenvalues inside a narrow energy window and over disorder realizations, which yields $\langle r\rangle$. The energy window, the number of realizations, and the treatment of disconnected clusters are specified in Sec.~\ref{sec:results}, after the discussion of the DOS.

In the localized regime, eigenvalues belonging to spatially separated states are uncorrelated and follow Poisson statistics, yielding $\langle r\rangle_{\mathrm{P}} = 2\ln 2 - 1 \approx 0.386$~\cite{Atas2013}.
In the delocalized regime, levels repel according to the random-matrix ensemble dictated by the system's symmetry class. 
For $t_2 \neq 0$ time-reversal symmetry is broken, and the bulk statistics are those of the Gaussian
unitary ensemble (GUE), with $\langle r\rangle_{\mathrm{GUE}} \approx 0.5996$ in the large-matrix
limit~\cite{Atas2013}. 
This value also applies to class D systems (corresponding to $\Delta=0$), where the particle-hole symmetry $E\to -E$ relates states of opposite energies, for energy windows excluding $E = 0$.

\subsection{Participation entropy}
\label{sec:pe}

To characterize the spatial structure and localization properties of the eigenstates, we compute the participation entropy (PE), defined as the R\'enyi entropy of the probability distribution of the wave-function amplitudes in the site basis~\cite{Luitz2014}.
Writing an eigenstate as $|\psi_n\rangle = \sum_{j=1}^{N_{\mathrm{occ}}} \psi_n(j)\,|j\rangle$, where $\{|j\rangle\}$ is the site basis of the $N_{\mathrm{occ}}$-dimensional Hilbert space, $|j\rangle$ being localized on the $j$th occupied site, the local probability weights are given by $w_n(j) = |\psi_n(j)|^2$, subject to $\sum_{j=1}^{N_{\mathrm{occ}}} w_n(j) = 1$.
The PE of order $q$ is defined as
\begin{equation}
S_q = \frac{1}{1-q}\,\ln \sum_{j=1}^{N_{\mathrm{occ}}} w_n(j)^q ,
\label{eq:Sq}
\end{equation}
where the sum is the generalized inverse participation ratio (IPR).

In this work, we focus on the $q=2$ participation entropy, for which
\begin{equation}
S_2 = -\ln \sum_{j=1}^{N_{\mathrm{occ}}} |\psi_n(j)|^4
\label{eq:S2}
\end{equation}
which is the logarithm of the inverse of the standard IPR and provides a direct measure of the number of lattice sites effectively occupied by the state.
For a localized state, $S_2$ saturates at a value independent of the system size, whereas for extended states spread over the lattice, $S_2$ scales as $\ln N_{\mathrm{occ}}$.
We compute $S_2$ for all eigenstates lying within the same target energy windows used for $\langle r\rangle$ and average over both states and disorder realizations to obtain $\langle S_2\rangle$.

\subsection{Topological Characterization}
\label{sec:topo}

To characterize the topological properties of systems subjected to site dilution and disorder, which (strongly) break translational invariance, we employ complementary global and local real-space topological diagnostics.

As a global topological indicator, we compute the Bott index \cite{Loring2010},
\begin{equation}
B=-\frac{1}{2\pi}\Im\mathrm{Tr}\left[\log\!\left(\hat V^{\phantom{\dagger}}\hat W^{\phantom{\dagger}}\hat V^\dagger\hat W^\dagger\right)\right],
\label{eq:bott}
\end{equation}
where $\hat W=\hat{\cal P} e^{i2\pi \hat X/L}\hat{\cal P}+(\mathbb{1}-\hat{\cal P})$ and $\hat V=\hat{\cal P} e^{i2\pi \hat Y/L}\hat{\cal P}+(\mathbb{1}-\hat{\cal P})$ are unitary projected position operators defined on a system of linear size $L$, with $\hat{\cal P}$ projecting onto occupied single-particle states.

To examine spatial variations and local topological properties, we complement the global diagnostic using the real-space local Chern marker (LCM) $C({\bf r})$ \cite{Bianco2011, Bau2024local}, whose bulk spatial average approaches a quantized nonzero value in the topological phase. 
For noninteracting systems, it is defined as
\begin{align}
C({\bf r})=4\pi\Im\bra{{\bf r}}\hat{\cal P}\hat{X} \hat{\cal Q}\hat{Y} \hat{\cal P} - \hat{\cal P}\hat{Y} \hat{\cal Q}\hat{X} \hat{\cal P}\ket{{\bf r}},
\label{Eq:marker}
\end{align}
where $\hat{\cal Q}=\mathbb{1}-\hat{\cal P}$ projects onto unoccupied states, and $\hat X,\hat Y$ are position operators.

Under PBC, we have used a periodic (exponential) position operator~\cite{Aligia1999, Prodan10, Molignini23, Oliveira2024}, which fixes edge anomalies for the LCM. 
These operators are defined as 
$\hat{X}(\hat{Y}) = \frac{L}{2\pi}\exp[i(2\pi n_{x(y)}/L)]$, where $n_\alpha$ is the unit cell index in the $\alpha$ direction. 
This choice also reestablishes the trace value, which vanishes for the Cartesian position operator \cite{Bianco2011}.
For systems with Anderson-type disorder, the LCM also fluctuates considerably while still conserving the bulk trace when one uses cartesian positions \cite{Bianco2011}. 
Using the exponential positions, one still observes fluctuations upon disorder, but now the total trace is conserved for weak impurities \cite {Oliveira2024}. 
Under OBC we have used the cartesian positions, as the system loses 

Finally, to provide a more rigorous and robust real-space characterization, we also employ the spectral localizer \cite{Cerjan2024,Setescac2025}. 
The spectral localizer analyzes the joint spectrum of the Hamiltonian and the position operators without relying on periodic boundaries, making it exceptionally well-suited for strongly disordered systems subject to progressive site dilution. 
This approach can be used for systems with both open (OBC) and periodic boundary conditions (PBC). 
Being computationally intensive, we restrict our analysis to supercells with PBC to validate the local markers results. 
We follow the implementation put forward in Ref.~\cite{doll2025topological} and write the periodic spectral localizer $\mathcal{L}^{\eta}(\mathbf{r},E)$ as
\begin{equation}
\mathcal{L}^{\eta}(\mathbf{r},E) = 
\begin{pmatrix}
D_{\eta}(\mathbf{r}) & s_x(\mathbf{r}) - i s_y(\mathbf{r}) \\
s_x(\mathbf{r}) + i s_y(\mathbf{r}) & -D_{\eta}(\mathbf{r})
\end{pmatrix}.
\end{equation}
with
\begin{equation}
D_{\eta}(\mathbf{r})=\delta_{XY}(\mathbf{r})
-\frac{1}{\eta}\left(H-E\right),
\quad
s_j(\mathbf{r})=
\sin\!\left[
\frac{\pi}{L}(X_j-x_j)
\right],
\end{equation}
and
\begin{equation}
\delta_{XY}(\mathbf{r})=\sum_{j=x,y}\{1-\cos\left[\frac{\pi}{L}(X_j-x_j)\right]\},
\end{equation}
where $\mathbf{r}=(x,y)$ represents the spatial coordinates of the probe center, $E$ defines the reference energy (such as the Fermi level), and $\eta$ is a positive tuning parameter. 
While formal mathematical theorems dictate strict analytical inequalities for $\eta$ and the macroscopic scaling parameter (here set to $L$) to rigorously guarantee the topological invariant, as discussed extensively in Ref. \cite{doll2025topological}. 
A practical guide for the implementation of the spectral localizer in finite lattices is presented in Refs. \cite{PhysRevLett.131.213801, PhysRevLett.132.073803}. 
From the spectral localizer we extract two local quantities at each position $\mathbf{r}$, the local index
\begin{equation}
C_{\mathrm{spectral}}(\mathbf{r})=\frac{1}{2}\,\mathrm{sig}\left[\mathcal{L}^{\eta}(\mathbf{r},E)\right],
\label{eq:Cspectral}
\end{equation}
where $\mathrm{sig}$ denotes the signature (number of positive minus number of negative eigenvalues), and the localizer gap
\begin{equation}
\mu_{\mathrm{spectral}}(\mathbf{r})=\min\left|\mathrm{spec}\left[\mathcal{L}^{\eta}(\mathbf{r},E)\right]\right|.
\label{eq:mugap}
\end{equation}
Since $C_{\mathrm{spectral}}(\mathbf{r})$ can only change where an eigenvalue of $\mathcal{L}^{\eta}$ crosses zero, a vanishing $\mu_{\mathrm{spectral}}(\mathbf{r})$ signals a boundary between regions with different local topology, whereas a finite $\mu_{\mathrm{spectral}}(\mathbf{r})$ indicates that the local index is robust against perturbations of strength smaller than $\mu_{\mathrm{spectral}}$.

\section{Results}
\label{sec:results}

\subsection{Vacancy-induced states and electronic localization}

We first examine how site dilution modifies the electronic structure of the Haldane model and, in particular, the emergence and localization properties of vacancy-induced in-gap states. 
\begin{figure}[b]
\centering
\includegraphics[width=1.0\linewidth]{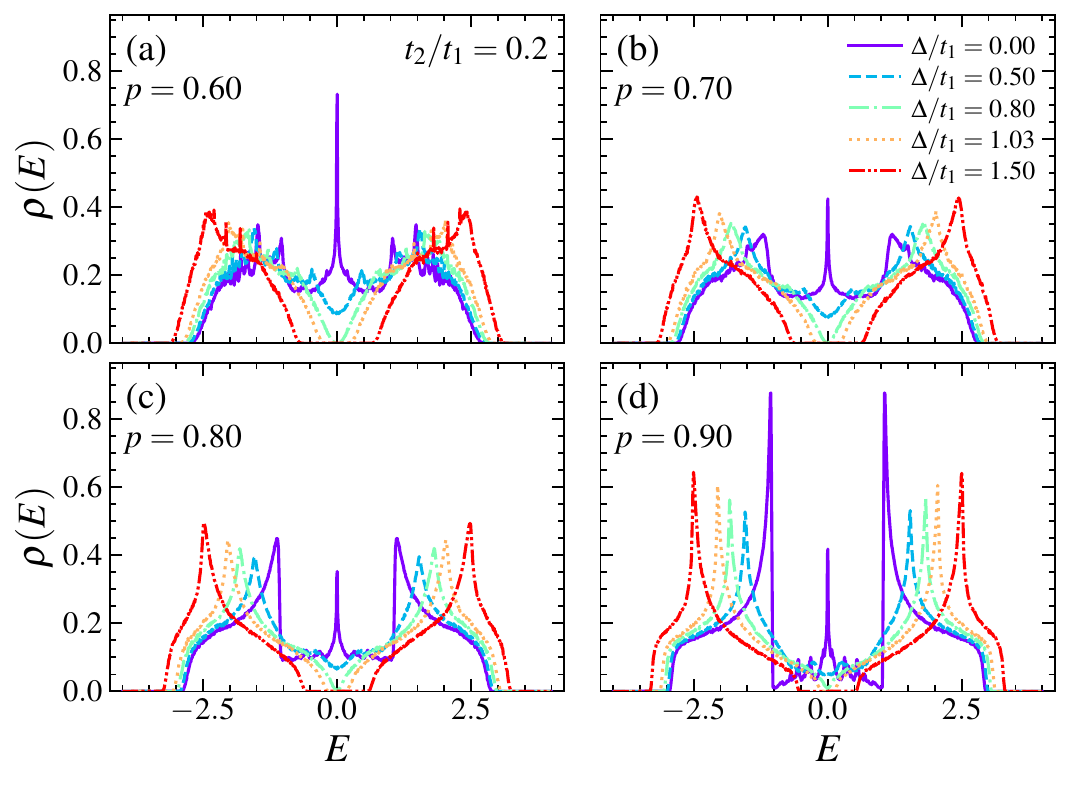}
\caption{
Disorder-averaged density of states $\rho(E)$ of the diluted Haldane model with $t_2/t_1=0.2$ for various occupation probabilities and fixed $L=39$. 
Different curves correspond to Semenoff masses $\Delta/t_1=0$, $0.50$, $0.80$, $1.03$, and $1.50$; the value $\Delta/t_1=1.03$ lies close to the clean-limit topological transition. The sharp peak at $E=0$ for $\Delta=0$ and the additional peaks for small $p$ originate from finite clusters; see text.}
\label{fig:dos}
\end{figure}
To this end, we diagonalize the Hamiltonian, Eq.~\eqref{eq:H}, for a given disorder configuration and fixed system size $L=39$ and repeat this procedure for many realizations to obtain the disorder-averaged density of states (DOS), displayed in Fig.~\ref{fig:dos} for several occupation probabilities $p$ and values of $\Delta$. 
We note that, although particle-hole symmetry is broken in individual disorder realizations for $\Delta\neq0$, the disorder-averaged DOS remains symmetric under $E\to-E$ for all $\Delta$. 
This symmetry arises because each disorder configuration and its counterpart obtained by exchanging sublattices $A$ and $B$ occur with equal probability. 
The sublattice exchange, when combined with the action of $\mathcal{C}$, maps the spectrum of $H$ onto its negative. 
For $p=0.90$ [Fig.~\ref{fig:dos}(d)], the DOS still retains the main features of the clean Haldane model, namely two bands separated by a region of very small $\rho(E)$ around $E=0$, with pronounced peaks at the band edges. 
The width of this region decreases as $\Delta$ approaches $\Delta_c$ and increases again for $\Delta=1.50$, in line with the closing and reopening of the clean system bulk gap, $2|\Delta-3\sqrt{3}\,t_2|$. 
Note, however, that this region is no longer devoid of states, since the vacancies induce in-gap states that give rise to a small but finite DOS. 
As $p$ decreases, the peaks at the band edges broaden and the gap is progressively filled, so that for $p=0.60$ [Fig.~\ref{fig:dos}(a)] $\rho(E)$ becomes a broad distribution with no clear trace of the clean band structure. 
The most prominent feature for $\Delta=0$ is the sharp peak at $E=0$, whose spectral weight increases as $p$ decreases. 
This peak is observed only for $\Delta=0$, for which the Hamiltonian obeys the particle-hole symmetry mentioned in Sec.~\ref{sec:model}.
In this case the spectrum of each connected cluster is symmetric under $E\to-E$, so that every cluster with an odd number of sites hosts at least one state exactly at $E=0$. 
Additional sharp peaks, such as those around $|E|\approx1.5$ in Fig.~\ref{fig:dos}(a), arise from states associated with small isolated clusters, as also observed in other lattices~\cite{Oliveira2025, Oliveira2026quantum}.





Having established the emergence of vacancy-induced in-gap states, we now examine their localization properties and how these evolve with dilution. 
We fix $\Delta=0.4$ and perform disorder averages over $N_{\rm r} = \max\{10^{6}/(2L^{2}),\,200\}$ independent realizations, where the lower bound of $200$ realizations ensures adequate statistics for the largest lattices. 
The level-spacing ratio and the participation entropy are computed using the eigenvalues and eigenstates, respectively, within the energy window $|E| \le 0.1\,t_1$ around the band center $E=0$. 
Disconnected clusters are not discarded; i.e., we diagonalize the full Hamiltonian including all clusters, and all eigenvalues and their corresponding eigenstates within this energy window are included in the statistical analysis. 
For this choice of parameters, the clean system is a Chern insulator, and the entire energy window considered  
lies within the bulk gap. 
Hence, under PBC, all states within this energy window are induced by vacancies, as illustrated in Fig.~\ref{fig:dos}(d).

\begin{figure}[t]
\centering
\includegraphics[width=0.8\linewidth]{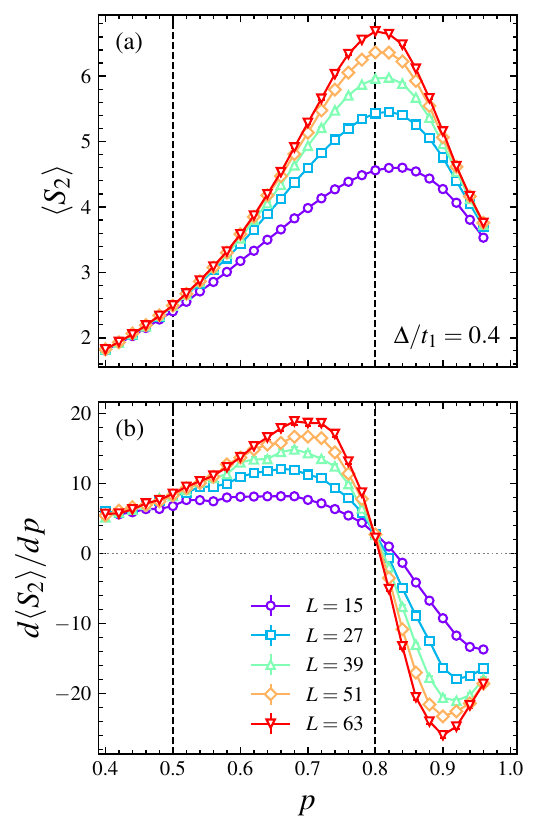}
\caption{(a) Participation entropy $\langle S_2\rangle$ and (b) its derivative $d\langle S_2\rangle/dp$ as functions of the occupation probability $p$, for eigenstates at $E=0$, $\Delta/t_1=0.4$, $t_2=0.2\,t_1$, and various lattice sizes $L$. The vertical dashed lines mark $p=1/2$ and $p\simeq0.80$. The latter corresponds to the maximum of $\langle S_2\rangle$, i.e., to the zero of $d\langle S_2\rangle/dp$, and provides an estimate of the quantum percolation threshold $p_q$.}
\label{fig:S2}
\end{figure}

We start with the participation entropy, shown in Fig.~\ref{fig:S2}(a). 
We first note that, for the honeycomb lattice with NN and NNN connections, the classical percolation threshold is $p_c\approx0.36$~\cite{Xun2022}, so that the range of $p$ considered here lies entirely above $p_c$.
Nonetheless, for $p\lesssim0.5$ the curves for different $L$ collapse onto each other, i.e., $\langle S_2\rangle$ is essentially independent of the system size.
Writing $\langle S_2\rangle \simeq D_2 \ln \langle N_{\rm occ}\rangle + {\rm const.}$, where $D_2$ is the (normalized) fractal dimension, this corresponds to $D_2=0$, indicative of localized eigenstates, in spite of the existence of a spanning cluster\cite{Oliveira2026quantum}.
This is in line with the expectation that $p_q>p_c$, since quantum interference may localize electronic states even when a geometrical path across the system is available~\cite{Oliveira2025, Oliveira2026quantum}. 
Interestingly, the curves only start to separate near $p=1/2$, which coincides with the percolation threshold of each triangular sublattice connected solely through NNN bonds~\cite{Malarz2024}. 
Since a purely geometric threshold does not, by itself, imply a localization transition in symmetry class A, we interpret $p\simeq1/2$ as the point where the localization length $\xi(p)$ becomes comparable to the smallest system size; the onset of NNN connectivity within each sublattice may nevertheless account for the rapid growth of $\xi$ in this region. 
As $p$ increases beyond $p\approx0.5$, $\langle S_2\rangle$ grows with $L$, suggesting that $\xi$ becomes comparable or exceeds the accessible system sizes. 
The maximum of $\langle S_2\rangle$, located at $p\simeq0.80$ by identifying the zero of $d\langle S_2\rangle/dp$ [Fig.~\ref{fig:S2}(b)], provides a preliminary estimate of the quantum percolation threshold, $p_q$ at $E=0$. 
For larger $p$, $\langle S_2\rangle$ decreases and the curves for different $L$ approach each other again, indicating that the vacancy-induced states at $E=0$ become increasingly localized as $p\to1$.



\begin{figure}[t]
\centering
\includegraphics[width=0.8\linewidth]{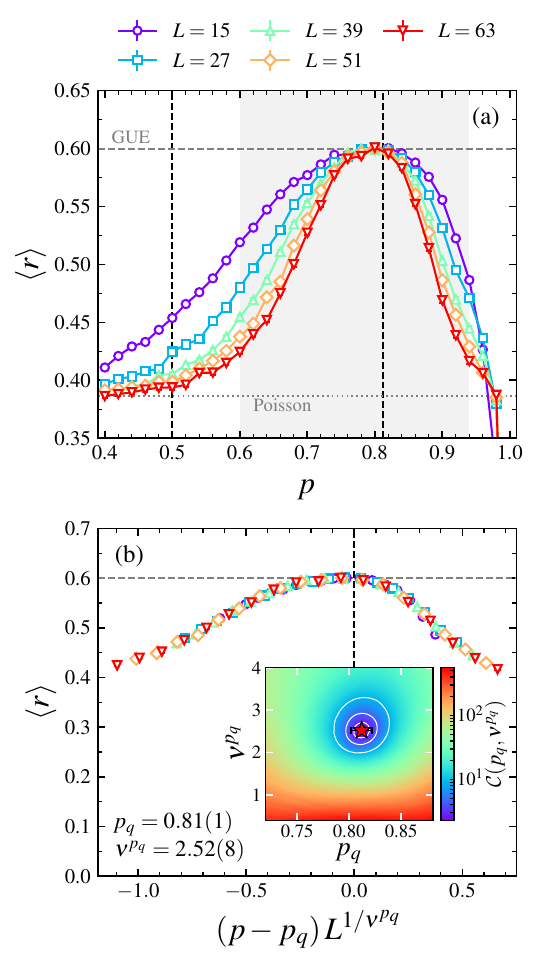}
\caption{
(a) Mean level-spacing ratio $\langle r\rangle$ as a function of the occupation probability $p$, for the same parameters as in Fig.~\ref{fig:S2}. 
The dashed and dotted horizontal lines indicate the GUE and Poisson reference values, respectively, while the vertical dashed lines mark $p=1/2$ and $p_q\simeq0.81$, the latter obtained from the collapse in (b). 
(b) Finite-size scaling collapse of $\langle r\rangle$ as a function of $(p-p_q)L^{1/\nu^{p_q}}$, obtained from the data in the shaded region of (a), with $p_q=0.81(1)$ and $\nu^{p_q}=2.52(8)$. 
The inset shows cost function quantifying the quality of the data collapse in the $(p_q,\nu^{p_q})$ plane, with the star marking its minimum.
} 
\label{fig:ratio}
\end{figure}

The level statistics, shown in Fig.~\ref{fig:ratio}(a), corroborate this picture. 
For small $p$, $\langle r\rangle$ approaches the Poisson value as $L$ increases, as expected for localized states. As $p$ increases, $\langle r\rangle$ rises towards the GUE value, which is approached only in a narrow window around $p\approx0.8$, close to the maximum of $\langle S_2\rangle$.
In this region, the curves for different system sizes approach a common value. 
In the intermediate region, $0.5\lesssim p\lesssim0.8$, $\langle r\rangle$ lies between the Poisson and GUE limits and decreases with $L$, consistent with the finite-size behavior of localized states whose localization length is comparable to the accessible system sizes. 
Away from the critical point, the scaling theory of localization for two-dimensional systems in symmetry class A~\cite{Altland1997} predicts that $\langle r\rangle$ flows towards the Poisson value as $L\to\infty$~\cite{Huckestein95,Evers08}.
Taken together, the participation entropy and the level statistics point to a localization-delocalization transition at $p\simeq0.8$.

\subsection{Quantum criticality and the topological phase diagram}
\label{sec:quantum-criticality}

To determine the quantum percolation threshold $p_q$ and the associated localization-length exponent $\nu^{p_q}$ more precisely, we assume a one-parameter finite-size scaling form~\cite{Fisher71, Barber83},
\begin{equation}
\langle r\rangle(p,L)=f\!\left[(p-p_q)L^{1/\nu^{p_q}}\right],    
\end{equation}
where $f$ is a scaling function and $\nu^{p_q}$ is the correlation-length exponent. 
When $\langle r\rangle$ is plotted as a function of the scaling variable $x=(p-p_q)L^{1/\nu^{p_q}}$, data for different $L$ and $p$ should collapse onto a single scaling curve in the vicinity of the critical point, as shown in Fig.~\ref{fig:ratio}(b). 
To determine $p_q$ and $\nu^{p_q}$, we approximate the scaling function by a polynomial expansion, $f(x)=\sum_{k=0}^{m} a_k x^k$, with $m=5$, and define a cost function $\mathcal{C}(p_q,\nu^{p_q})$ \cite{Houdayer2004}. 
The cost function quantifies the deviations of the data from the fitted scaling curve, so that the best collapse corresponds to its global minimum within the $(p_q,\nu^{p_q})$ parameter space, shown in the inset of Fig.~\ref{fig:ratio}(b). 
The uncertainties of $p_q$ and $\nu^{p_q}$ are estimated by a parametric bootstrap, in which each data point $\langle r\rangle(p,L)$ is resampled from a Gaussian distribution centered at its measured value, with a width given by its standard error. The cost function is minimized again for each resampled data set, and the quoted errors are the standard deviations of the resulting optimal parameters.
This procedure yields $p_q=0.81(1)$ and $\nu^{p_q}=2.52(8)$. 
The latter agrees, within error bars, with the value $\nu\simeq2.59$ reported for the integer quantum Hall transition~\cite{Slevin09}. 
Irrelevant scaling corrections, which are known to be sizable in the quantum Hall problem \cite{Obuse2012}, are neglected in the one-parameter scaling form adopted here. 
Given the finite system sizes considered, the agreement between these exponents supports the identification of the dilution-driven transition at $p_q$ with the integer quantum Hall universality class, as expected for a topological localization-delocalization transition in two-dimensional systems of symmetry class A.

\begin{figure}[t]
\centering
\includegraphics[width=0.99\linewidth]{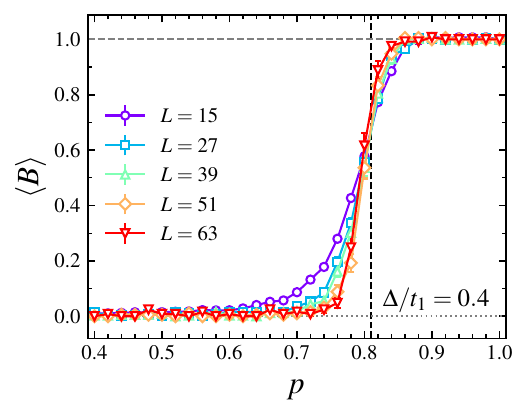}
\caption{Disorder-averaged Bott index $\langle B\rangle$ as a function of the occupation probability $p$, for the same parameters as in Fig.~\ref{fig:S2}. 
The vertical dashed line marks $p_q\simeq0.81$, obtained from the finite-size scaling collapse in Fig.~\ref{fig:ratio}(b).
}
\label{fig:bott}
\end{figure}

Having identified the quantum percolation threshold and characterized its critical behavior, we now examine its relation to the global topological properties of the system.
Figure~\ref{fig:bott} shows that the Bott index changes from $\langle B\rangle=0$ to $\langle B\rangle=1$ in a narrow window around $p\approx0.8$, with the transition becoming increasingly sharp as $L$ increases. 
Within our numerical resolution, the location of this topological transition coincides with the maximum of $\langle S_2\rangle$ and the region where $\langle r\rangle$ approaches the GUE value and becomes nearly independent of system size.

The origin of this behavior lies in the interplay between topology and localization in symmetry class A. 
In two-dimensional systems belonging to class A, the Chern number of the occupied states can only change through a closing of the mobility gap at the Fermi level, where the localization length diverges~{\cite{Halperin82,Huckestein95,Evers08}. 
In other words, the delocalized states found around $p\simeq0.81$ at $E=0$ are precisely those that mediate the transition between the trivial and the Chern insulating phases of the diluted Haldane model. 
This identifies the microscopic mechanism behind the transition. 
The symmetry of the disorder-averaged DOS under $E\to-E$ suggests a scenario in which the critical energies of the two vacancy-induced bands lie at $\pm\varepsilon(p)$ for $p>p_q$, with $E=0$ inside the mobility gap and $\langle B\rangle=1$. 
Within this scenario, as $p$ decreases, the two critical energies approach each other and annihilate at $E=0$ for $p=p_q$. 
For $p<p_q$ no critical energy remains and all states are localized, i.e., the diluted system is a trivial Anderson insulator.

\begin{figure}[t]
\centering
\includegraphics[width=0.95\linewidth]{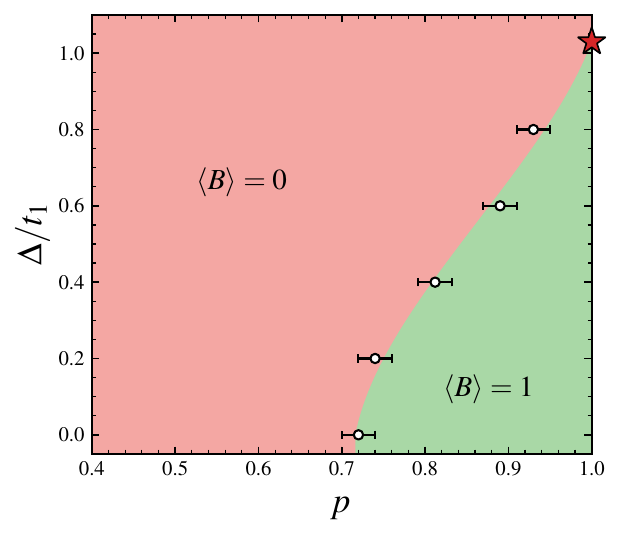}
\caption{Phase diagram in the $(p,\Delta/t_1)$ plane for $t_2=0.2\,t_1$ at $E=0$. 
The red and green regions correspond to $\langle B\rangle=0$ (trivial insulator) and $\langle B\rangle=1$ (Chern insulator), respectively. Open circles with error bars mark the quantum percolation threshold $p_q(\Delta)$ estimated from the crossing of the $\langle r\rangle$ curves for different system sizes. The star at $p=1$ marks the clean-limit transition $\Delta_c=3\sqrt{3}\,t_2\approx1.04\,t_1$.}
\label{fig:r_vs_M_colormap}
\end{figure}

To establish whether the coincidence between the quantum percolation threshold and the global topological transition extends beyond this particular choice of parameters, we repeat the analysis for several values of the Semenoff mass.
The resulting topological phase diagram in the $(p,\Delta)$ plane is shown in Fig.~\ref{fig:r_vs_M_colormap}. 

For each value of $\Delta$ considered, the quantum percolation threshold $p_q(\Delta)$, extracted from the crossing of the $\langle r\rangle$ curves for different $L$, coincides within error bars with the boundary between the $\langle B\rangle=0$ and $\langle B\rangle=1$ regions. 
These results indicate that the mechanism identified for $\Delta/t_1=0.4$ holds along the whole transition line. 
As $\Delta$ increases, the clean system bulk gap $2|\Delta-\Delta_c|$ shrinks and a smaller vacancy concentration suffices to destroy the Chern phase, so that $p_q$ grows with $\Delta$. In the limit $p\to1$ the phase boundary ends at the clean-limit transition, $\Delta\to\Delta_c=3\sqrt{3}\,t_2$, marked by the star in Fig.~\ref{fig:r_vs_M_colormap}.


\subsection{Real-space structure of topological domains}
\label{sec:real-space-structure}

\begin{figure*}[t]
\centering
\includegraphics[scale = 0.55]{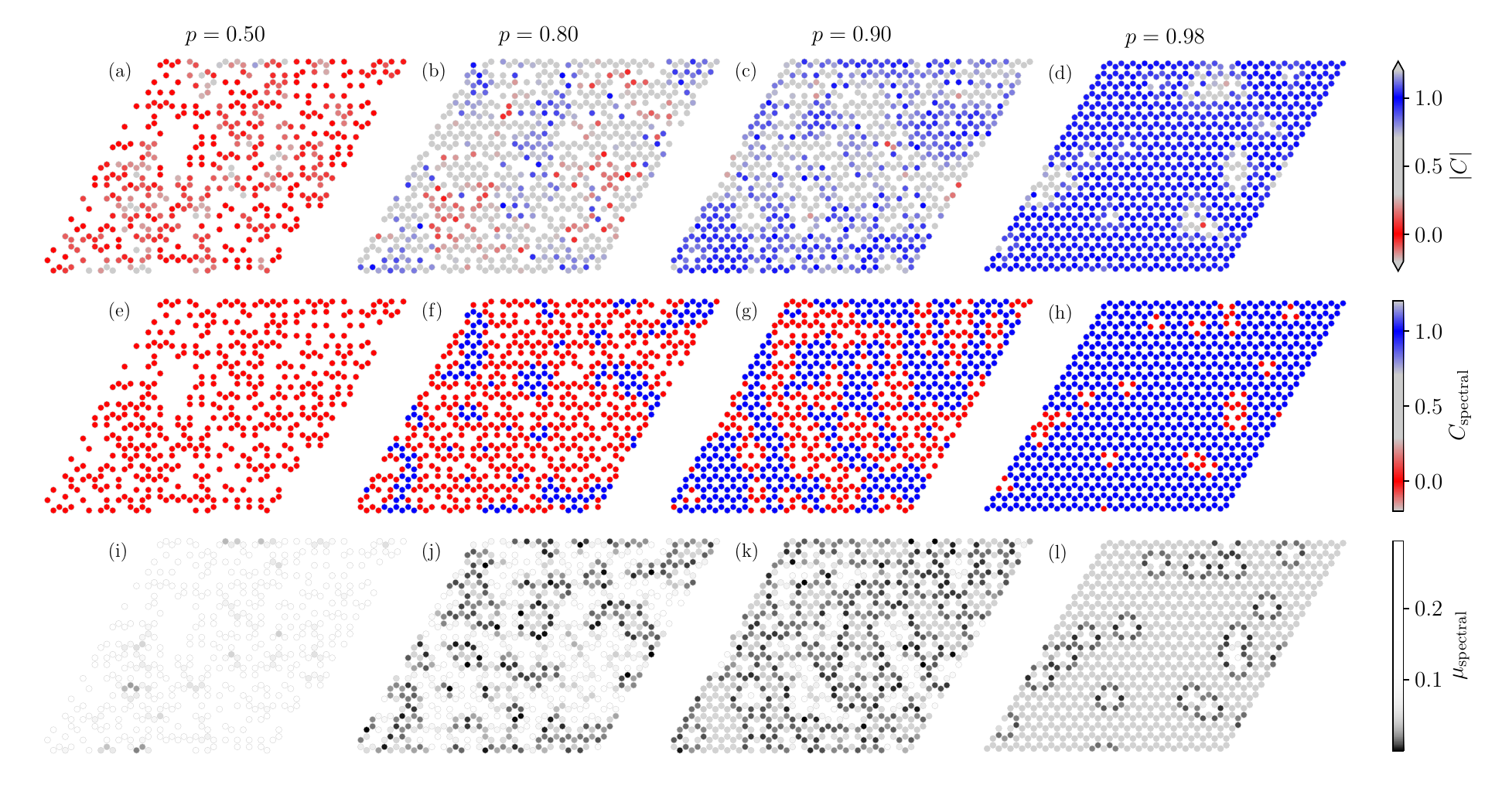}
\caption{Real-space topological characterization of single disorder realizations of the diluted Haldane model with $L=21$ and $t_2=0.2\,t_1$, $\Delta/t_1=0.4$, $p=\{0.50$, $0.80$, $0.90$, $0.98$\} (columns). (a)--(d) Absolute value of the local Chern marker $|C(\mathbf{R})|$, Eq.~\eqref{Eq:marker}; (e)--(h) local index of the spectral localizer, $C_{\mathrm{spectral}}$; (i)--(l) localizer gap $\mu_{\mathrm{spectral}}$, where dark sites indicate a vanishing gap and track the domain walls between trivial and topological regions.}
\label{fig:real_space_topological}
\end{figure*}

The preceding analysis establishes the correspondence between electronic delocalization and the global topological phase transition. 
It does not, however, reveal how the Chern phase emerges in real space as the lattice is progressively filled.
To address this issue, Fig.~\ref{fig:real_space_topological} shows spatial maps of the three local diagnostics introduced in Sec.~\ref{sec:topo} for individual disorder realizations with $\Delta/t_1=0.4$ and $L=21$, namely the absolute value of the local Chern marker $|C(\mathbf{r})|$, Eq.~\eqref{Eq:marker}, the local index of the spectral localizer $C_{\mathrm{spectral}}(\mathbf{r})$, Eq.~\eqref{eq:Cspectral}, and the localizer gap $\mu_{\mathrm{spectral}}(\mathbf{r})$, Eq.~\eqref{eq:mugap}, all evaluated at $E=0$.

For $p=0.50$, well below $p_q$, the local diagnostics consistently indicate that the sample is topologically trivial. 
$|C(\mathbf{r})|$ is essentially zero on every occupied site [Fig.~\ref{fig:real_space_topological}(a)], $C_{\mathrm{spectral}}=0$ throughout the sample [Fig.~\ref{fig:real_space_topological}(e)], and $\mu_{\mathrm{spectral}}$ remains finite everywhere [Fig.~\ref{fig:real_space_topological}(i)], indicating the absence of topological domain walls.
This is consistent with $\langle B\rangle=0$ and with the localized character of the states at $E=0$ found in Figs.~\ref{fig:S2}--\ref{fig:bott}. 
At $p=0.80$, the picture changes qualitatively. 
The LCM takes intermediate values, $|C(\mathbf{r})|\approx0.5$, over most of the sample [Fig.~\ref{fig:real_space_topological}(b)], which reflects the fact that $C(\mathbf{r})$ is constructed from the occupied-state projector $\hat{\cal P}$ and probes the local topology over a characteristic spatial scale that increases as the transition is approached. 
The spectral localizer resolves this structure and shows that the sample is split into interpenetrating domains with $C_{\mathrm{spectral}}=1$ and $C_{\mathrm{spectral}}=0$ of comparable spatial extent [Fig.~\ref{fig:real_space_topological}(f)], separated by extended lines along which $\mu_{\mathrm{spectral}}$ approaches zero [Fig.~\ref{fig:real_space_topological}(j)]. 
For $p=0.90$ the topological domains have merged into a connected region that spans the whole sample, while the trivial regions are reduced to finite islands enclosed by domain walls [Figs.~\ref{fig:real_space_topological}(c), (g) and (k)]. 
Finally, for $p=0.98$ almost every site belongs to a topological region, and the trivial regions shrink to small pockets around isolated vacancies [Figs.~\ref{fig:real_space_topological}(d) and (h)], each surrounded by a closed ring of vanishing localizer gap [Fig.~\ref{fig:real_space_topological}(l)]. 
These rings provide a real-space interpretation of the vacancy-induced in-gap states identified in the DOS [Fig.~\ref{fig:dos}(d)], since the states associated with such closed domain walls are spatially confined to the vicinity of the vacancies.

This sequence suggests a simple real-space picture of the transition. 
The diluted sample consists of interpenetrating trivial and topological domains, and the domain walls between them, where the localizer gap closes, are expected to host chiral boundary modes. 
For $p<p_q$ the topological domains form finite islands, so that their boundary modes form closed loops, consistent with the localized character of the states at $E=0$. 
For $p>p_q$, the relative abundance of trivial and topological domains is reversed. 
As $p$ increases further, the trivial domains become finite islands embedded in a spanning topological region. 
On this side of the transition, the states at $E=0$ are again localized, and the sample as a whole carries $\langle B\rangle=1$. 
Only at the point where the trivial domains cease to percolate can the domain walls extend across the whole sample and support delocalized states at $E=0$. 
This scenario is closely related to the semiclassical percolation picture of the integer quantum Hall transition, in which the plateau transition is associated with  the percolation of the boundaries between regions with different local filling~\cite{Trugman83,Chalker88,Lee1993}. 
In the present case, however, the domains are not produced by a smooth random potential but by the geometric disorder of the diluted lattice itself.

This real-space picture naturally raises the question of how the geometric percolation of the topological domains relates to the quantum percolation threshold $p_q$.

\subsection{Geometric percolation of topological regions}

To quantify the geometric connectivity of the topological regions and determine its relation to electronic localization, we perform a cluster analysis based on the LCM.
We use the LCM rather than the spectral localizer because it requires a single diagonalization per disorder realization, instead of one per lattice site.
We classify each occupied site as topological when $C(\mathbf{r}) \in [0.9,1.1]$ and use the Hoshen--Kopelman algorithm~\cite{Hoshen76}  
to identify, for each disorder realization, whether a cluster of topological sites (NN neighbors) spans the sample. 
The fraction of realizations in which such a cluster exists defines the percolation probability $R_L(p)$ of the topological sites, shown in Fig.~\ref{fig:RL_scaling}(a) for $\Delta/t_1=0.4$. 
$R_L$ vanishes for small $p$, where the topological domains are finite, and approaches unity as $p\to1$, with a crossover between these two limits that becomes sharper as $L$ increases, as expected for a percolation transition~\cite{Stauffer1992}. 
Assuming the same one-parameter scaling form used for $\langle r\rangle$, $R_L(p)=g\!\left[(p-p_c^{\mathrm{top}})L^{1/\nu^{\mathrm{top}}}\right]$, the data for all system sizes collapse onto a single scaling curve [Fig.~\ref{fig:RL_scaling}(b)], and the minimization of the cost function [inset of Fig.~\ref{fig:RL_scaling}(b)] yields $p_c^{\mathrm{top}}=0.897(8)$ and $\nu^{\mathrm{top}}=1.36(4)$. 
The uncertainties of $p_c^{\mathrm{top}}$ and $\nu^{\mathrm{top}}$ are estimated by the same bootstrap procedure used for $p_q$ and $\nu^{p_q}$, except that each data point $R_L(p)$ is resampled from a binomial distribution with $400$ samples and success probability given by its measured value.
Under OBC, we obtain the same threshold within our numerical accuracy (Appendix~\ref{appendix:OBC}).

\begin{figure}[t]
\centering
\includegraphics[width=0.9\columnwidth]{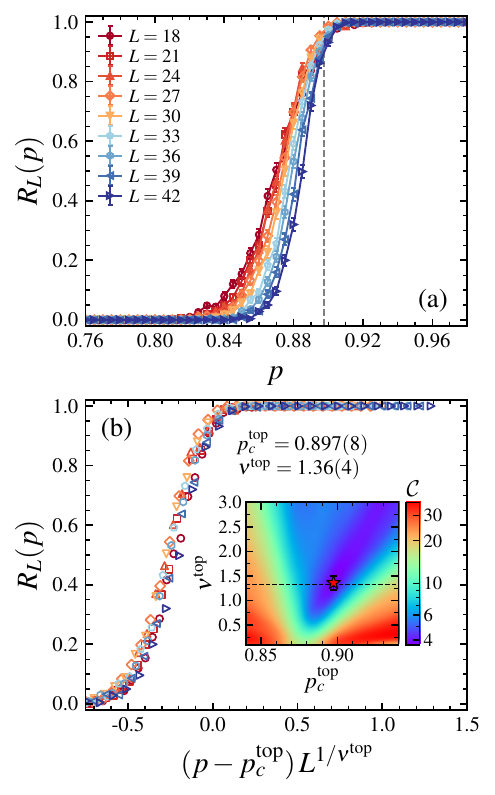}
\caption{
(a) Percolation probability $R_L(p)$ of the topological sites as a function of $p$, for several system sizes $L$; the vertical dashed line marks {$p_c^{\mathrm{top}}=0.897$}. 
(b) Finite-size scaling collapse of the data in (a) as a function of {$(p-p_c^{\mathrm{top}})L^{1/\nu^{\mathrm{top}}}$, with $p_c^{\mathrm{top}}=0.897(8)$} and $\nu^{\mathrm{top}}=1.36(4)$. 
The inset shows the cost function {$C(p_c^{\mathrm{top}},\nu^{\mathrm{top}})$} of the collapse; the star marks its minimum {$(p_c^{\mathrm{top}},\nu^{\mathrm{top}})$}, and the horizontal dashed line marks the classical percolation exponent $\nu^{p_c}=4/3$, which lies inside the low-cost valley. 
Data for $\Delta/t_1=0.4$.
}
\label{fig:RL_scaling}
\end{figure}

Two features of this result deserve attention. 
First, the topological percolation threshold lies above the quantum percolation threshold obtained from the level statistics for the same Semenoff mass, $p_c^{\mathrm{top}} =0.897(8)>p_q=0.81(1)$ (see Fig.~\ref{fig:r_vs_M_colormap}), and there is no a priori reason for the two to coincide. 
The emergence of critical states at $E=0$ and the associated change in $\langle B\rangle$ only require that the trivial domains cease to percolate, so that the domain walls close into loops around finite trivial islands, whereas $R_L$ probes the geometric connectivity of sites whose local Chern marker is close to its quantized topological value. 
This criterion effectively excludes a layer around each domain wall whose width is set by the localization length, which diverges at $p_q$. 
The topological sites identified by this criterion therefore form an eroded version of the Chern domains, which spans the sample only at larger occupation probabilities than those required to establish electronic connectivity, thus providing a physical interpretation of $p_c^{\mathrm{top}}>p_q$. 
Second, and most importantly, the topological domains percolate with a critical exponent consistent with that of classical two-dimensional percolation. 
The minimum of the cost function in the inset of Fig.~\ref{fig:RL_scaling}(b) gives $\nu^{\mathrm{top}}=1.36(4)$, in agreement with the exact value $\nu^{p_c}=4/3$ of standard percolation~\cite{Stauffer1992}. 
This result can be understood in light of the separation between the two thresholds, $p_c^{\mathrm{top}}>p_q$. 
Since the electronic localization length is still finite at $p_c^{\mathrm{top}}$, whether a site is classified as topological depends only on its environment within a finite distance, so that the topological sites define a percolation problem with short-range correlations, which belongs to the universality class of uncorrelated two-dimensional percolation~\cite{Weinrib83,Weinrib84}. 
Thus, although they are identified by a quantum and nonlocal marker, the Chern domains percolate exactly as in the classical geometric problem.

It is worth stressing that this exponent differs from $\nu^{p_q}=2.52(8)$ obtained from the finite-size scaling of $\langle r\rangle$ in Fig.~\ref{fig:ratio}, and that there is no contradiction between the two results. 
$R_L$ probes the geometric connectivity of the topological domains, whose percolation correlation length diverges with the classical percolation exponent, whereas $\langle r\rangle$ probes the localization length of the electronic states, whose critical behavior is governed by both quantum tunneling between neighboring domain-wall modes and quantum interference. 
In the network-model description of the integer quantum Hall transition, it is the interplay between tunneling at the saddle points of the underlying potential and quantum interference along the network that changes the critical behavior from classical percolation, with $4/3$ to quantum localization, with $\nu\approx2.6$~\cite{Chalker88,Lee1993}.

\section{Conclusions}
\label{sec:conclusions}

We have investigated the interplay between geometric percolation, electronic localization, and topology in the site-diluted Haldane model.
The model provides a minimal microscopic setting in which to explore the extent to which the percolation picture of the integer quantum Hall plateau transition \cite{Trugman83, Chalker88, Lee1993} survives in the absence of Landau quantization and smooth disorder.

Our results establish that the quantum percolation threshold $p_q(\Delta)$ at $E=0$ coincides, within numerical accuracy, with the global topological phase boundary separating the Chern and trivial insulating phases. 
In the absence of particle-hole symmetry, we find no evidence of an intervening metallic phase,
in contrast with the particle-hole-symmetric bond-diluted Chern insulator studied in Ref.~\cite{Pachhal25}.
Finite-size scaling of the level-spacing ratio yields a localization-length exponent $\nu^{p_q}=2.52(8)$ for $\Delta/t_1=0.4$ and $t_2/t_1=0.2$, consistent with the universality class of the integer quantum Hall plateau transition \cite{Slevin09, Obuse2012, Puschmann2019, Dresselhaus2022}. 
These findings extend the connection between electronic localization and topological criticality to systems in which disorder directly modifies the lattice connectivity.

The real-space analysis reveals a distinct aspect of the transition. Site dilution generates interpenetrating trivial and topological domains, whose interfaces are resolved by the closing of the spectral-localizer gap. 
However, spanning clusters of sites characterized by a nearly quantized local Chern marker emerge only at a larger occupation probability, $p_c^{\mathrm{top}}>p_q$. 
The corresponding geometric correlation-length exponent, $\nu^{\mathrm{top}}=1.36(4)$, is consistent with classical two-dimensional percolation \cite{Stauffer1992}. 
Similar critical behavior is obtained under open boundary conditions. 
The separation between the two thresholds implies that the global Chern phase can exist without a spanning cluster of nearly quantized local Chern markers. 
Since the electronic localization length remains finite at the geometric transition, the emergence of classical percolation criticality is consistent with the expected short-range correlations of the local topological marker \cite{Weinrib83, Weinrib84}.

Our findings thus identify two distinct critical phenomena in a single microscopic model: the quantum localization transition governing global topology and the geometric percolation of locally topological regions. 
This distinction provides a complementary perspective on the network description of the integer quantum Hall transition \cite{Chalker88, Lee1993} and on the recently proposed vacancy-driven mechanism for the destruction of the Chern phase \cite{Ding26}.
The interplay between the two characteristic length scales may also help elucidate the origin of the apparently nonuniversal critical exponents reported in geometrically disordered topological systems \cite{Ivaki2020, Sahlberg2020, Ivaki2022}.
It also motivates extending the present real-space approach to amorphous, quasicrystalline, and vacancy-engineered topological systems, such as ultracold atoms, photonic and mechanical lattices, as well as to experimental platforms in which local topology can be spatially resolved
\cite{Grover2022, Ferguson2023}.

\section{DATA AVAILABILITY}

The data and code that support the findings of this article are openly available on Zenodo~\cite{oliveira_2026_25343731}.

\section*{ACKNOWLEDGMENTS}
The authors acknowledge financial support from the Brazilian agencies CAPES,
CNPq, and FAPERJ. W.S.O. also acknowledges grant from FAPERJ [E-26/202.289/2026 -
SEI-260003/010130/2026]. S.d.A.S.-J acknowledges funding support from FAPERJ, Grant No. SEI-260003/010064/2026. 
C.L. acknowledges financial support from the Deutsche Forschungsgemeinschaft (DFG, German Research Foundation) within Project-ID 314695032 -- SFB 1277.

\appendix

\section{Results for open boundary conditions}
\label{appendix:OBC}

\begin{figure*}[t]
    \includegraphics[scale = 0.55]{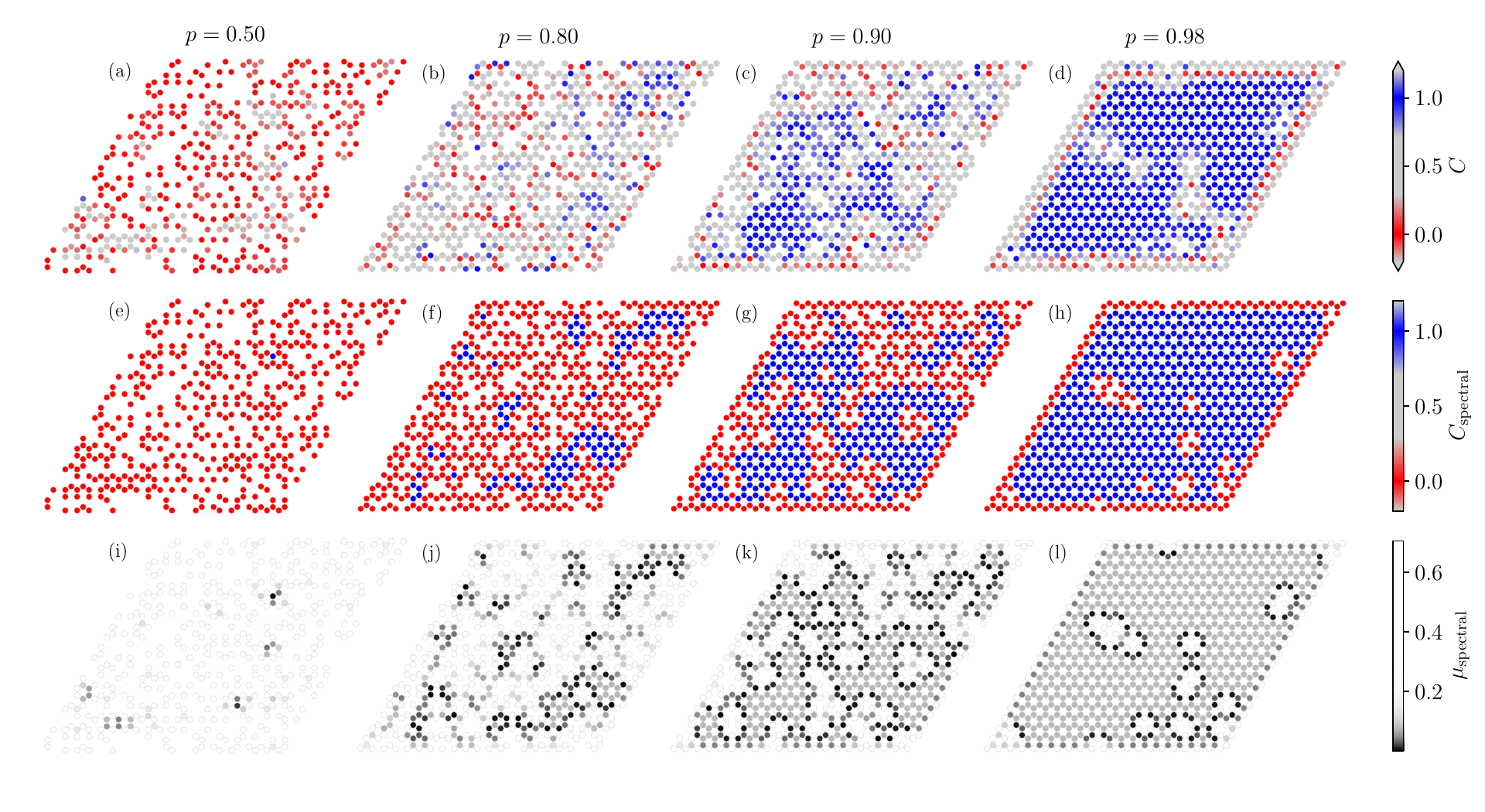}
    \caption{Real-space topological characterization of single disorder realizations of the diluted Haldane model with $L=21$ and $t_2=0.2\,t_1$, $\Delta/t_1=0.4$, $p=\{0.50$, $0.80$, $0.90$, $0.98$\} (columns) under OBC. (a)--(d) The local Chern marker $C(\mathbf{R})$, Eq.~\eqref{Eq:marker}; (e)--(h) local index of the spectral localizer, $C_{\mathrm{spectral}}$; (i)--(l) spectral gap $\mu_{\mathrm{spectral}}$.}
    \label{fig:OBC_markers_app}
\end{figure*}

In finite geometries with open boundary conditions (OBC), the spectral localizer is typically formulated using an equivalent tuning parameter, $\kappa$~\cite{Cerjan2024}. 
For systems described by bounded Hamiltonians, rigorous analytical limits guarantee that $\kappa$ accurately resolves the nontrivial topology. 
Specifically, $\kappa$ is constrained from below by $E_{\text{gap}}/(L/2)$, where $E_{\text{gap}}$ is the bulk spectral gap and $L/2$ represents the distance from the sample's center to its boundary, and bounded from above by a value dependent on the operator norms of the Hamiltonian and its coordinate commutators.

Nevertheless, because the formal inequalities underlying this upper bound are exceedingly conservative for finite lattices, practical numerical implementations generally relax this strict constraint~\cite{PhysRevLett.132.073803, PhysRevLett.131.213801}. 
Motivated by Ref.~\cite{Cerjan2024}, we choose $\kappa$ based on the lower bound $\kappa \geq E_{\mathrm{gap}}/(L/2)$ to facilitate the identification of topological boundary modes. 
In this OBC framework, the explicit matrix representation of the spectral localizer reads
\begin{equation}
\mathcal{L}^{\kappa}(\mathbf{r},E) = 
\begin{pmatrix}
D(E) & s_x(\mathbf{r}) - i s_y(\mathbf{r}) \\
s_x(\mathbf{r}) + i s_y(\mathbf{r}) & -D(E)
\end{pmatrix},
\end{equation}
with the block components defined as
\begin{equation}
D(E) = H - E,
\qquad
s_j(\mathbf{r}) = \kappa(X_j - x_j).
\end{equation}

Under OBC, the real space spectral localizer still provides a quantized local topological response, while the LCM fluctuates considerably away from the integer values $C=\{0,1\}$ as  shown in Fig.~\ref{fig:OBC_markers_app}(a)-(h). 
For small $p$, both topological diagnostics are dominated by vanishing values over almost the entire lattice; see panels (a) and (e). 
As the occupation probability $p$ increases, small topological \emph{islands} emerge throughout the flakes, as shown in panels (b) and (f) for $p=0.80$. 
For $p=0.9$ we can already observe a large number of realizations in which the spatial extent of the topological clusters is comparable to the linear size of the entire system, as in the case of PBC.

Unlike in the PBC case, where boundary effects are absent, here we need to adopt a different criterion for identifying a percolating topological cluster due to boundary-induced deviations from the bulk values of the topological markers.
Even for $p\to 1$, the LCM exhibits non-integer values within a region typically extending two unit cells from the edges of the flake, as we observe in panel (d) for $p=0.98$. 
The spectral localizer, in turn, typically exhibits a boundary region extending over only one unit cell, as displayed in panel (h).
Therefore, following the same practical choice as in the PBC case, here we also use the LCM to characterize a percolating cluster now requiring a linear extent of $L-4$ (measured in units of the cell size). 
Using this criterion, panels (c) and (g) present a non-percolating and a percolating topological marker configuration, respectively: in panel (c), the topological cluster falls one unit cell short of the required linear extent $L-4 = 21-4$ in the $\hat{x}$ direction, while the topological cluster in panel (g) satisfied this criterion.     

\begin{figure}[t]
    \includegraphics[width=1.0\columnwidth]{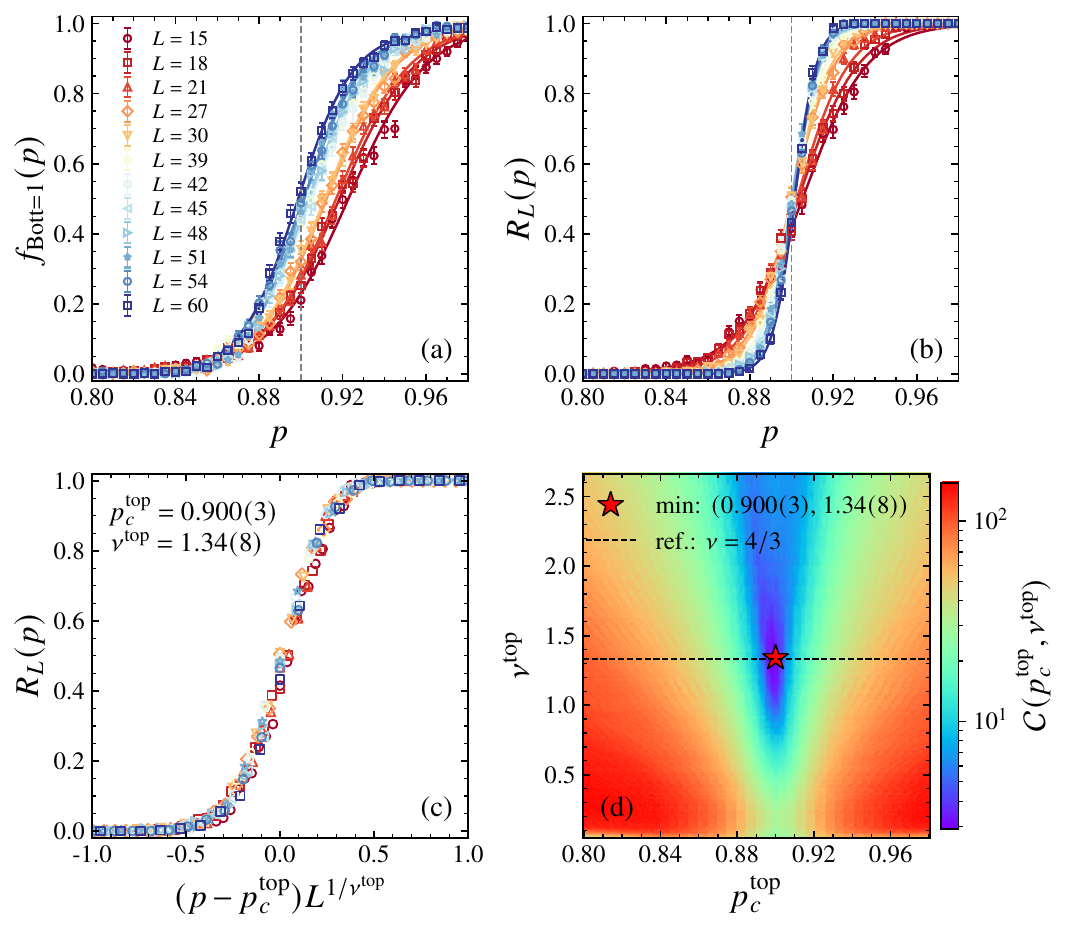}
    \caption{(a) Fraction of realizations with $B=1$ and (b) percolation ratio as a function of $p$. (c) Finite-size scaling collapse of the percolation ratio, and (d) cost function in the $\nu^{\mathrm{top}}$-$p_c^{\mathrm{top}}$ parameter space. 
    The dashed line in (d) represents the geometric percolation exponent while the red star marks the minimum of the cost function.
    }
    \label{fig:OBC_collapse}
\end{figure}

To probe the signatures of topological percolation, we again use the percolation ratio, as in the PBC case, now adopting the new percolation criterion. 
Upon increasing $p$, both the Bott index and the percolation ratio approach unity. 
The transition point cannot be unambiguously determined from the Bott index [see  Fig.~\ref{fig:OBC_collapse}(a)]. 
Near the topological percolation threshold, the $R_L(p)$ curves for different lattice sizes cross at $p\to 0.9$ [panel (b)]. 
This behavior again motivates a finite-size scaling analysis to collapse the data by adjusting both the critical exponent $\nu^{\mathrm{top}}$ and the topological percolation threshold $p_c^{\mathrm{top}}$. 
In Fig.~\ref{fig:OBC_collapse}(c) we present the collapsed data, where $\nu^{\mathrm{top}} =1.34(8)$ and $p_c^{\mathrm{top}} =0.900(3)$ are obtained by minimizing the cost function presented in panel (d). 
The red star indicates the minimum of the cost function in the $p_c^{\mathrm{top}} \times \nu^{\mathrm{top}}$ parameter space. 
These values agree, within our numerical accuracy, with $p_c^{\mathrm{top}}=0.897(8)$ and $\nu^{\mathrm{top}}=1.36(4)$ obtained under PBC [Fig.~\ref{fig:RL_scaling}], showing that the topological percolation threshold does not depend on the boundary conditions.



\color{black}

\bibliography{qp-haldane.bib}

\end{document}